\documentclass[11pt]{article}

\newif\ifnotes
\notesfalse

\usepackage[T1]{fontenc}
\usepackage{lmodern}
\usepackage[margin=1in]{geometry}
\usepackage{amsmath,amssymb,amsthm}
\usepackage{microtype}
\usepackage{xcolor}

\usepackage[
  pagebackref=true,
  colorlinks=true,
  linkcolor=purple,
  filecolor=purple,
  citecolor=purple,
  urlcolor=purple
]{hyperref}
 
\usepackage{orcidlink}

\usepackage[capitalise,noabbrev]{cleveref}

\newcommand{\F}{\mathbb{F}}
\newcommand{\E}{\mathbb{E}}
\newcommand{\zo}{\{0,1\}}
\newcommand{\poly}{\mathrm{poly}}
\newcommand{\negl}{\mathrm{negl}}

\newcommand{\cA}{\mathcal{A}}
\newcommand{\cD}{\mathcal{D}}
\newcommand{\cS}{\mathcal{S}}

\newcommand{\cL}{\mathcal{L}}

\DeclareMathOperator{\Ber}{Ber}
\DeclareMathOperator{\Adv}{Adv}
\DeclareMathOperator{\SD}{SD}
\DeclareMathOperator{\wt}{wt}
\DeclareMathOperator{\Supp}{Supp}

\newcommand{\cind}[1][]{\approx_{#1}}

\newtheorem{theorem}{Theorem}[section]
\newtheorem{lemma}[theorem]{Lemma}
\newtheorem{corollary}[theorem]{Corollary}

\theoremstyle{definition}
\newtheorem{definition}[theorem]{Definition}
\newtheorem{remark}[theorem]{Remark}

\theoremstyle{plain}

\newtheorem{ithm}{Informal Theorem}
\newtheorem{icrl}[ithm]{Informal Corollary}
\crefname{ithm}{Informal Theorem}{Informal Theorems}
\Crefname{ithm}{Informal Theorem}{Informal Theorems}
\crefname{icrl}{Informal Corollary}{Informal Corollaries}
\Crefname{icrl}{Informal Corollary}{Informal Corollaries}

\ifnotes
  \newcommand{\nathan}[1]{\textsf{\textcolor{orange!70!black}{Nathan: #1}}}
  \newcommand{\prashant}[1]{\textsf{\textcolor{blue}{Prashant: #1}}}
\else
  \newcommand{\nathan}[1]{}
  \newcommand{\prashant}[1]{}
\fi

\title{Computational Bernoulli Smoothing and Worst-Case Errors in LPN Reductions}
\author{%
  Nathan Geier\orcidlink{0000-0002-1687-6950}\\
  \small National University of Singapore\\
  \small\texttt{nathangeier.cs@gmail.com}
  \and
  Prashant Nalini Vasudevan\orcidlink{0000-0001-6880-795X}\\
  \small National University of Singapore\\
  \small\texttt{prashvas@nus.edu.sg}
}
\date{}

\begin{document}

\maketitle

\thispagestyle{empty}
\setcounter{tocdepth}{2}
{
  \pagestyle{empty}
  \hypersetup{linkcolor=black}
  \begin{abstract}
  Learning Parity with Noise (LPN) is a central problem in modern
  post-quantum cryptography. Recently, Aggarwal et~al.\ (TCC~2026)
  proposed a new approach toward establishing worst-case foundations for the hardness of
  LPN in the low-noise regime. Their reduction turns an
  average-case LPN solver into two algorithms such that, for every
  (worst-case) linear code, either one decodes noisy codewords of that
  code or the other distinguishes noisy codewords of its dual from
  uniform. Their main technique, \emph{computational code smoothing},
  relaxes a requirement of earlier reductions: noisy dual codewords
  need only be computationally pseudorandom, rather than statistically
  close to uniform. 
  
  However, their result requires random Bernoulli
  errors for the decoding alternative (so only the code is worst case)
  and fixed-weight noise for the dual distinguishing alternative (rather than the more common Bernoulli noise).
  We remove both of these restrictions using a new analytical technique.

  As our main technical tool, we establish a computational Bernoulli
  perturbation bound for finite groups, which may be of independent
  interest. We show that if multiplying a random group element from some distribution $D$ by a fixed element
  with probability $\beta<1/2$ produces an $\varepsilon$-pseudorandom
  distribution, then $D$ itself is
  $\varepsilon/(1-2\beta)$-pseudorandom. This bound is tight. As a
  result, for Bernoulli-weighted sums in abelian groups, we show that
  revealing any $k$ coefficients increases the
  distinguishing advantage by at most a factor of
  $(1-2\beta)^{-k}$. This can be viewed as the computational
  generalization of the Bernoulli smoothing technique of Yu and Zhang
  (CRYPTO~2021).
  \end{abstract}
  \clearpage
  \tableofcontents
  \clearpage
}

\section{Introduction}
\label{sec:introduction}

The Learning Parity with Noise (LPN) problem~\cite{C:BFKL93} is one of
the main hardness assumptions in cryptography. It has been used to
construct a wide range of primitives, including efficient
authentication protocols~\cite{EC:KPCJV11}, commitments and
zero-knowledge proofs~\cite{AC:JKPT12}, oblivious
transfer~\cite{CANS:DavDowNas14}, collision-resistant hash
functions~\cite{EC:BLVW19}, and public-key
encryption~\cite{FOCS:Alekhnovich03,C:YuZha16}.
LPN is closely related to the Learning With Errors (LWE)
problem~\cite{STOC:Regev05}, which has led to major advances such as
fully homomorphic encryption~\cite{FOCS:BraVai11} and attribute-based
encryption for circuits~\cite{STOC:GorVaiWee13}.
Both problems are believed to be hard even for quantum algorithms,
which makes them important foundations for post-quantum cryptography.

The goal in LPN is to recover a hidden vector from
random linear equations over bits with noisy answers.
The input consists of a random binary matrix $A$ and a vector
$y=As+e$, where $s$ is a hidden random secret and each coordinate
of the error vector $e$ independently equals one with probability
$\eta$, the noise rate. All arithmetic is modulo two, and in particular, addition is bitwise XOR.
The search problem asks to recover $s$, while the decision problem
asks to distinguish $(A,y)$ from a uniformly random independent pair.
Thus LPN can also be viewed as decoding, or recognizing, noisy
codewords of a random linear code.
Both the computational difficulty of LPN and the cryptographic
constructions it supports depend strongly on the noise rate.

A central question is whether the average-case hardness required
by these applications can be based on worst-case complexity
assumptions. For LWE, reductions from worst-case lattice problems
provide such a foundation~\cite{STOC:Regev05,STOC:Peikert09}.
For LPN, Brakerski et~al.~\cite{EC:BLVW19} gave the first such
reduction, basing average-case LPN hardness on worst-case decoding
for balanced binary linear codes. Their reduction, however,
requires an LPN noise rate very close to one half.
Yu and Zhang~\cite{C:YuZha21} extended this approach to a broader
class of codes and obtained reductions for constant-noise LPN,
using subexponential codeword lengths and assuming subexponential
hardness of the underlying worst-case decoding problem.
Both works rely on \emph{statistical code smoothing}, and their
results leave open the low-noise regime relevant to applications such as public-key
encryption.

To overcome these limitations, Aggarwal
et~al.~\cite{EPRINT:AGNTV26} propose \emph{computational smoothing}.
Their approach forms random sparse linear combinations of the
equations in a decoding instance, and requires only that the
coefficient vectors of the new equations be computationally
indistinguishable from uniform, rather than statistically close to
uniform.
They obtain a reduction that turns an average-case LPN solver into
two algorithms such that, for every code, either the first decodes
noisy codewords of that code, or the second distinguishes noisy
codewords of its dual from uniform, at the corresponding noise
parameters.
Under the (non-standard) worst-case assumption that these two tasks
are simultaneously hard for the same code, this yields LPN hardness
at inverse-polynomial noise rates, including the low-noise regime
left open by earlier work.

Their analysis, however, imposes two distributional restrictions.
On the decoding side, the error vector $e$ must consist of
independent Bernoulli bits, so the guarantee on the first algorithm is worst-case only
in the code and the success probability is averaged over the
errors. In particular, such a guarantee does not generally amplify by repeating
the decoder on the same instance.
On the dual side, the distinguishing problem solved by the second algorithm uses errors of fixed
Hamming weight instead of the usual Bernoulli noise model.
In the reduction, this corresponds to selecting a fixed number of
equations in each random linear combination.
Removing these restrictions requires controlling the dependence
between the randomized equations and their errors using only
computational pseudorandomness. They explicitly identify the
extension to worst-case errors and Bernoulli randomization as an
open challenge.

In this work, we resolve this challenge through a computational
generalization of Bernoulli smoothing. The resulting reduction
handles worst-case bounded-weight errors and Bernoulli
randomization, with stronger decoding guarantees that we describe
next.

\subsection{Our Results}
\label{sec:our-results}

We show how to remove both of these restrictions. Our reduction
works for worst-case errors of bounded weight on the decoding side,
and uses Bernoulli noise on the dual side.

Before stating the result, we recall some standard terminology.
The binary linear code generated by a matrix $A\in\F_2^{m\times n}$
is the set $\{As:s\in\F_2^n\}$ of codewords of length $m$.
In a decoding instance, we are given a noisy codeword $y=As+e$,
where $s\in\F_2^n$ is the secret and $e\in\F_2^m$ is the error
vector.
The dual code consists of all vectors in $\F_2^m$ that are
orthogonal to every codeword, and by a noisy dual codeword we mean
a uniformly random dual codeword plus a noise vector.

We state our main result informally below.
Besides the code and the error, it involves a parameter
$\theta\in(0,1/2)$, which we call the Bernoulli noise rate and
which can be chosen freely.
For a noise rate $\tau\in(0,1/2)$, a Bernoulli noise rate $\theta$,
and a codeword length $m$, we define
\[
  W:=\min\left\{m,\left\lfloor
      \frac{\log(1-2\tau)}{\log(1-2\theta)}
    \right\rfloor\right\}.
\]
In the theorem, $\tau$ is the noise rate at which the LPN solver
succeeds.
We explain the roles of $\theta$ and $W$ after stating the result.

\begin{ithm}[see \cref{thm:lpn-reduction}]
\label{ithm:lpn-reduction}
Suppose there is an efficient average-case LPN solver that succeeds
with non-negligible probability at noise rate $\tau\in(0,1/2)$.
Fix $\theta\in(0,1/2)$ and a codeword length $m$, and let $W$ be as
defined above.
Then there are efficient algorithms $\cS$ and $\cD$ such that, for
every binary linear code with full-rank generator matrix
$A\in\F_2^{m\times n}$ and every error vector $e\in\F_2^m$ of
weight at most $W$, at least one of the following holds:
\begin{enumerate}
  \item For every secret $s\in\F_2^n$, given $A$ and the noisy
  codeword $y=As+e$, with overwhelming probability, the algorithm $\cS$ outputs a list of candidate
  secrets that contains $s$.
  \item Given $A$ and $e$ as advice, the algorithm $\cD$
  distinguishes noisy codewords of the dual code from uniform,
  where the noise consists of independent Bernoulli bits of noise
  rate $\theta$.
\end{enumerate}
\end{ithm}

The task in the second alternative can equivalently be phrased as
distinguishing the syndrome $r^TA$ from uniform, where
$r\leftarrow\Ber(\theta)^m$ (see \cref{rem:syndrome-dual-lpn}).

\paragraph{Decoding Guarantee.}
The first alternative gives us an efficient list decoder that
succeeds with overwhelming probability.
To get a single answer from the list, we can pick the candidate
$s'$ for which $As'$ is closest to the received word $y$.
Whenever the list contains $s$, this candidate satisfies
$\wt(y-As')\leq\wt(e)$, so it is a valid decoding.
When unique decoding is possible,\footnote{For a full-rank generator
matrix, uniqueness holds when the maximum allowed error weight is
less than half the minimum distance of the code.}
this choice recovers the original secret.

\paragraph{Error Advice and Bernoulli Errors.}
In the second alternative, $\cD$ is given as advice the same error
vector on which the decoder fails; we call such error vectors bad.
If the errors come from an efficiently sampleable distribution, we
can look for suitable advice by sampling errors and testing the
corresponding distinguishers.
If bad errors have non-negligible density, this search is
efficient. If their density is negligible, then decoding succeeds
with overwhelming probability over errors in the supported weight
range.
Applying this to Bernoulli errors, we get the following corollary.

\begin{icrl}[Bernoulli Errors, see \cref{cor:lpn-bernoulli-errors}]
\label{icrl:lpn-bernoulli-errors}
With the same setup as \cref{ithm:lpn-reduction}, there are efficient algorithms $\cS$ and $\cD_{\mathrm{Ber}}$ satisfying the following. Consider a binary linear code with full-rank generator matrix $A$
and errors $e\leftarrow\Ber(\eta)^m$, where $0\leq\eta<1/2$,
such that
\[
  \Pr_{e\leftarrow\Ber(\eta)^m}[\wt(e)>W]=\negl.
\]
Suppose that, for some secret $s$, the algorithm $\cS$ fails to
list-decode $As+e$ with non-negligible probability over $e$ and
the internal randomness of $\cS$.
Then, given only $A$, the algorithm $\cD_{\mathrm{Ber}}$ distinguishes noisy codewords of the dual
code with Bernoulli noise of rate $\theta$ from uniform.
\end{icrl}

In other words, unless such a dual distinguisher exists, the
decoder succeeds with overwhelming probability over Bernoulli
errors.
This improves on the reduction
of~\cite{EPRINT:AGNTV26} in two ways: on the ``primal'' side, we can handle worst-case noise instead of just random noise; on the dual side, we can handle the more natural Bernoulli noise rather than fixed-weight noise.
The quantitative version of this result
(\cref{cor:lpn-bernoulli-errors}) also covers the case where the
error weight exceeds $W$ with non-negligible probability.

\paragraph{The Reduction.}
As in~\cite{EPRINT:AGNTV26}, our reduction takes random linear
combinations of the equations in the decoding instance, but we
include each equation independently with probability $\theta$.
The bound $W$ is the largest $w\leq m$ such that the XOR of $w$
independent $\Ber(\theta)$ bits is a Bernoulli bit with rate at
most $\tau$.
So as long as $e$ has weight at most $W$, the error in each random
combination has rate at most $\tau$, and the solver can still
handle it.
The syndrome $r^TA$ in the second alternative of
\cref{ithm:lpn-reduction} is exactly the coefficient vector of one
of these random combinations.

\paragraph{Handling Bernoulli Coefficients.}
The main difficulty in the analysis is that the coefficient vector
$r^TA$ of a random combination and its error $r^Te$ are both
computed from the same random vector $r$, so they are not
independent.
The LPN solver, however, is only guaranteed to work on samples
whose coefficient vectors are uniform and whose errors are
independent of them.
Note that the error $r^Te$ depends only on the bits of $r$ in the
support of $e$.
So it suffices to show that $r^TA$ remains pseudorandom even to a
distinguisher that is also shown these bits.

To prove this, we develop computational generalizations of the
Bernoulli smoothing techniques of Yu and Zhang~\cite{C:YuZha21},
ultimately obtaining the same quantitative bounds as their
statistical analysis.
Our main technical tool relates two distinguishing tasks for a sum
of group elements with random Bernoulli coefficients.
In the first task, a distinguisher is given a single group element,
and has to decide whether it is the sum or a uniformly random
element.
In the second task, the distinguisher is also shown some of the
Bernoulli coefficients of the sum, or, in the uniform case,
independent Bernoulli bits in their place.
Our tool bounds how much more a distinguisher can learn in the
second task, that is, when, in addition to seeing the entire sum,
it is shown some of the coefficients.

More precisely, let $G$ be a finite abelian group with efficient
group operations, fix $g_1,\ldots,g_m\in G$, and consider
\[
  Y:=X+\sum_{i=1}^m B_i g_i,
\]
where $X$ is a $G$-valued random variable and the
$B_i\leftarrow\Ber(\beta)$ are mutually independent bits, also
independent of $X$, with $0\leq\beta<1/2$.
Let $U_G$ denote the uniform distribution on $G$, let
$S\subseteq[m]$ be any set of $k$ indices, and write
$B_S:=(B_i)_{i\in S}$ for the corresponding coefficients.
The first task is then to distinguish $Y$ from $U_G$, and the
second is to distinguish $(Y,B_S)$ from $(U_G,\Ber(\beta)^k)$,
where the two components of the latter pair are independent.
Our main technical result is a computational Bernoulli
perturbation bound for arbitrary finite groups
(\cref{thm:bernoulli-removal}).
Its coefficient-exposure corollary for abelian groups
(\cref{cor:bernoulli-exposure}) implies that
if every efficient distinguisher has advantage at most
$\varepsilon$ in the first task, then every efficient distinguisher
has advantage at most $\varepsilon/(1-2\beta)^k$ in the second:
\[
  Y\cind[\varepsilon]U_G
  \quad\Longrightarrow\quad
  (Y,B_S)
  \cind[\varepsilon/(1-2\beta)^k]
  \bigl(U_G,\Ber(\beta)^k\bigr),
\]
where $\cind[\varepsilon]$ denotes computational
indistinguishability with advantage at most $\varepsilon$.

In our reduction, we apply this bound with $G=\F_2^n$ and $X=0$, with $g_i$
being the $i$-th row of $A$, with $B_i=r_i$, and $\beta=\theta$, so
that the sum $\sum_i r_i g_i$ is exactly the coefficient vector
$r^TA$ of a random combination.
We take $S$ to be the support of $e$, so that $k=\wt(e)\leq W$.
As noted above, the bits of $r$ in the support of $e$ determine the
error $r^Te$ of that combination.
So if $r^TA$ is pseudorandom, then it remains pseudorandom together
with its error $r^Te$, and the loss factor satisfies
$(1-2\theta)^k\geq1-2\tau$ by the choice of $W$.
This is how we control the dependence between the randomized LPN
equations and their errors.

\subsection{Technical Overview}
\label{sec:technical-overview}

In this subsection, we give an overview of our reduction and its
analysis.
We first describe how we turn a decoding instance into an LPN
instance, and why the resulting instance is not distributed
exactly like a real LPN instance.
We then explain our main tool, which handles Bernoulli
perturbations computationally (\cref{subsec:overview-bernoulli}).
Finally, we show how the pieces fit together
(\cref{subsec:overview-reduction}).

Throughout, let $\cA$ be an efficient average-case LPN solver for
$n$-bit secrets and $t$ samples at noise rate $\tau$, with
non-negligible success probability $\varepsilon$.
We fix a full-column-rank matrix $A\in\F_2^{m\times n}$ and a
Bernoulli noise rate $\theta\in(0,1/2)$, and let $W$ be the
corresponding error bound defined in \cref{sec:our-results}.
We also fix a secret $s\in\F_2^n$ and an error vector
$e\in\F_2^m$ of weight $w\leq W$.
Our goal is to recover $s$ from $y=As+e$.\footnote{For simplicity,
in this overview we assume that the code generated by $A$ has
minimum distance greater than $2W$, so that decoding within
distance $W$ is unique.
The formal results do not need this assumption, and output a list
of candidates instead.
We also omit the details of how we handle the fact that the error
weight is unknown, which is routine.}

\medskip
Like the earlier code-smoothing
reductions~\cite{EC:BLVW19,C:YuZha21,EPRINT:AGNTV26}, we
rerandomize the equations by taking sparse random linear
combinations of them.
We sample a matrix $R\leftarrow\Ber(\theta)^{t\times m}$, so that
each new equation includes each of the original equations
independently with probability $\theta$.
To also rerandomize the secret, we independently sample a uniform
mask $z\leftarrow\F_2^n$ and set $u:=s+z$.
The transformed instance is then
\[
  \bigl(RA,\;Ry+(RA)z\bigr)
  =
  \bigl(RA,\;(RA)u+Re\bigr).
\]
The new secret $u$ is uniform and independent of $R$, and once we
recover $u$, we also recover $s$ by adding $z$.
Since $e$ is fixed and the rows of $R$ are independent, each entry
of $Re$ is the XOR of $w$ independent $\Ber(\theta)$ bits.
By the standard formula for the bias of such an XOR (see
\cref{lem:bernoulli-xor}), we get
\[
  Re\sim\Ber(\tau_w)^t,
  \qquad
  \tau_w:=\frac{1-(1-2\theta)^w}{2}.
\]
Because $w\leq W$, we have $\tau_w\leq\tau$.
(If needed, this known smaller noise rate can be raised to $\tau$
by adding independent noise.)

Our overall strategy is to run the solver $\cA$ on the transformed
instance.
If $\cA$ returns the masked secret $u$, then $u+z$ is the original
secret $s$.
If the transformed instance were distributed exactly like an
average-case LPN instance, that is, if $RA$ were uniform and $Re$
were independent of $RA$, then $\cA$ would recover $u$ with
probability at least $\varepsilon$.
Repeating with fresh $R$ and $z$ would then recover $s$ with
overwhelming probability.
In general, however, the transformed instance is not distributed
like a real LPN instance, and $\cA$ may fail on it.
We show that whenever this happens, the failure of $\cA$ can be
turned into a distinguisher for noisy codewords of the dual code.
So either the decoder succeeds, or this distinguisher does.
The rest of this overview explains how we construct the
distinguisher.

\medskip
The first obstacle to this approach is that $RA$ and $Re$ are not
independent.
Since both are computed from the same matrix $R$, the coefficient
matrix $RA$ can reveal a lot of information about the errors $Re$.
The solver, on the other hand, is only guaranteed to work when the
coefficients are uniform and the errors are independent of them.
Looking at a single row $r\leftarrow\Ber(\theta)^m$ of $R$, we
therefore need to compare the distributions
\[
  (r^TA,r^Te)
  \qquad\text{and}\qquad
  \bigl(U_n,\Ber(\tau_w)\bigr),
\]
where $U_n$ is uniform on $\F_2^n$ and the two components of the
second pair are independent.

The statistical smoothing reductions
of~\cite{EC:BLVW19,C:YuZha21} show that the two joint
distributions above are statistically close if $\theta$ is large enough, for appropriate
classes of matrices. This choice of $\theta$ is too large for our purposes, however, and following~\cite{EPRINT:AGNTV26}, we instead aim for a
computational guarantee, starting from the computational
pseudorandomness of $r^TA$.

If $\cA$ fails on the transformed instance, this gives us a test
that takes as input both a coefficient vector and its error bit.
A challenge from the dual-code problem, however, contains only
$r^TA$, and not the hidden selector vector $r$ or its error parity
$r^Te$.
So we cannot simply feed this challenge to the joint test.
Instead, we need an efficient transformation, which may use $A$
and $e$, that turns an attack on the pair into an attack on the
syndrome alone.
By providing such a transformation for Bernoulli selector vectors
and every fixed error of bounded weight, we remove the
distributional restrictions left by the analysis
of~\cite{EPRINT:AGNTV26}.

Distinguishing $r^TA$ from uniform is exactly the syndrome
distinguishing problem, which is the dual-code alternative in our
theorem.
To see this, note that multiplying a noisy dual codeword with noise vector $r$ by $A^T$
cancels its codeword part and leaves $A^Tr$, which is the
transpose of $r^TA$.
Conversely, given a syndrome, we can sample uniformly from the
vectors with that syndrome.
Both transformations preserve the distinguishing advantage;
\cref{rem:syndrome-dual-lpn} gives the exact correspondence.

\subsubsection{Computational Bernoulli Perturbations}
\label{subsec:overview-bernoulli}

We want to reveal the Bernoulli selectors that determine the
error while controlling the loss in pseudorandomness. Even for
one selector, this involves two steps: first derive a
pseudorandomness guarantee for the sum without its contribution,
then restore that contribution with a fresh Bernoulli bit and
reveal that bit. We begin with the removal bound needed for the
first step, in the bitwise-XOR setting.

Let $X$ be an $\F_2^n$-valued random variable, fix $g\in\F_2^n$,
and set $Y:=X+Bg$, where $B\leftarrow\Ber(\beta)$ is independent
of $X$ and $0\leq\beta<1/2$.
Yu and Zhang~\cite{C:YuZha21} proved the following statistical
Bernoulli smoothing bound:
\[
  \SD(Y,U_n)\geq(1-2\beta)\SD(X,U_n).
\]
Its short proof, which we recall in \cref{lem:statistical-bernoulli},
compares statistical distances using the reverse triangle
inequality.
However, viewed as a way of transforming distinguishers, this
argument is non-constructive: it does not tell us how to turn a
given efficient test for $X$ into an efficient test for $Y$.
In the computational setting, we need such an explicit
transformation.

Our transformation is simple.
Given a distinguisher $D$, we sample an independent
$B'\leftarrow\Ber(\beta)$ and define
\[
  \widehat D(x):=D(x+B'g)\oplus B'.
\]
In other words, $\widehat D$ adds its own Bernoulli perturbation to
its input, runs $D$, and flips the output of $D$ whenever it added
$g$.
To see why the effect of the perturbation cancels, write
$p_0:=\Pr[D(X)=1]$ and $p_1:=\Pr[D(X+g)=1]$.
Considering the four possible values of $(B,B')$ and using
$g+g=0$, we get
\begin{align*}
  \Pr[\widehat D(Y)=1]
  &=(1-\beta)^2p_0+\beta(1-\beta)p_1\\
  &\quad+\beta(1-\beta)(1-p_1)+\beta^2(1-p_0)\\
  &=\beta+(1-2\beta)p_0.
\end{align*}
The two terms involving $p_1$ cancel, since they have equal and
opposite coefficients.
For a uniform input, the same calculation gives
$\Pr[\widehat D(U_n)=1]
 =\beta+(1-2\beta)\Pr[D(U_n)=1]$.
Subtracting the two and taking absolute values, we obtain
\[
  \Adv_{\widehat D}(Y,U_n)
  =(1-2\beta)\Adv_D(X,U_n).
\]
Thus \cref{lem:bernoulli-involution} achieves the statistical
factor $1-2\beta$ with an explicit transformation that makes a
single call to $D$.

\medskip
Using this transformation, we can now explicitly provide selected coefficients
of an XOR sum to the distinguisher.
Let $S$ index $k$ fixed vectors $g_i\in\F_2^n$, and write
\[
  Y=Z+\sum_{i\in S}B_i g_i,
  \qquad B_S:=(B_i)_{i\in S},
\]
where the $B_i\leftarrow\Ber(\beta)$ are mutually independent and
independent of the rest of the sum, $Z$.
By removing the Bernoulli perturbations one at a time, we see that
if $Y$ is pseudorandom then so is $Z$, with a loss of a factor of
$(1-2\beta)^{-k}$ in the distinguishing advantage.
Next, we add the selected terms back using fresh coefficients
$B'_S\leftarrow\Ber(\beta)^k$, and reveal these coefficients.
If we start from the real $Z$, this gives exactly the distribution
$(Y,B_S)$.
If we start from a uniform $Z$, the group component remains uniform
even conditioned on $B'_S$, since adding the selected terms only
shifts a uniform vector by a known amount.
Writing $\cind[\delta]$ for computational indistinguishability
with advantage at most $\delta$, we obtain
\[
  Y\cind[\delta]U_n
  \quad\Longrightarrow\quad
  (Y,B_S)
  \cind[\delta/(1-2\beta)^k]
  \bigl(U_n,\Ber(\beta)^k\bigr),
\]
where the two components on the right are independent.
The full transformation is given in
\cref{cor:bernoulli-involution-exposure}.

\begin{remark}[Beyond Bitwise XOR]
\label{rem:overview-general-groups}
The perturbation bound extends to arbitrary finite groups
(\cref{thm:bernoulli-removal}).
Coefficient exposure extends to arbitrary subsets of the
coefficients in abelian groups, and to suffixes in general groups
(\cref{cor:bernoulli-exposure,cor:bernoulli-suffix-exposure}).
\end{remark}

\subsubsection{Putting the Reduction Together}
\label{subsec:overview-reduction}

We now return to the LPN instance.
Let $S:=\Supp(e)$, so that $|S|=w$, and write $A_i$ for the $i$-th
row of $A$.
Then
\[
  r^TA=\sum_{i\notin S}r_iA_i+\sum_{i\in S}r_iA_i,
  \qquad
  r^Te=\bigoplus_{i\in S}r_i.
\]
We apply the guarantee from \cref{subsec:overview-bernoulli} with rate $\beta=\theta$ and the
selected vectors $A_i$ for $i\in S$, and then take the parity of
the revealed coefficients.
This parity is exactly the error $r^Te$, and it has distribution
$\Ber(\tau_w)$.
Therefore,
\[
  r^TA\cind[\delta]U_n
  \quad\Longrightarrow\quad
  (r^TA,r^Te)
  \cind[\delta/(1-2\theta)^w]
  \bigl(U_n,\Ber(\tau_w)\bigr).
\]
More constructively, \cref{lem:lpn-parity} implements exactly the
conversion we needed above: it turns an attack on the joint
distributions into an attack on the syndrome, retaining exactly a
factor $(1-2\theta)^w$ of its advantage.

Now let $p$ be the probability that $\cA$ recovers the uniform
masked secret in a single run on a transformed instance at noise
rate $\tau_w$.
If $p\geq\varepsilon/2$, then independent repetitions recover the
secret with overwhelming probability.
Under the uniqueness assumption we made for this overview, a
candidate $s'$ is correct exactly when $\wt(y-As')\leq W$, so
anyone can recognize a successful decoding.
This gives the decoding alternative.

Otherwise, $p<\varepsilon/2$.
In this case, we use a hybrid argument over the $t$ row--error
pairs, that is, the pairs of a coefficient vector and its error
bit.
Let
\[
  P:=(r^TA,r^Te),
  \qquad
  Q:=\bigl(U_n,\Ber(\tau_w)\bigr).
\]
Given $t$ such pairs, our test forms their coefficient matrix $M$
and error vector $v$, samples a uniform secret $u$, and checks
whether $\cA(M,Mu+v,\tau_w)$ returns $u$.
If all the pairs come from $Q$, this is exactly the average-case
LPN experiment, so the test accepts with probability at least
$\varepsilon$.
If all of them come from $P$, it accepts with probability $p$, which is less than $\varepsilon/2$.
By replacing the pairs one at a time and choosing the hybrid
position uniformly at random, we obtain a distinguisher between
$P$ and $Q$ with advantage at least $\varepsilon/(2t)$.
Applying \cref{lem:lpn-parity} then gives a syndrome distinguisher
with advantage at least
\[
  \frac{\varepsilon(1-2\theta)^w}{2t}
  \geq
  \frac{\varepsilon(1-2\tau)}{2t},
\]
where the last inequality uses $w\leq W$.

Note that the test generates its own uniform secret, so it can
check whether the solver has recovered it.
The only information it needs about the instance on which decoding
failed is $A$ and the error advice $e$: these allow it to generate
the other real row--error pairs and to apply
\cref{lem:lpn-parity}.
Also, the decoder and the distinguisher are defined without
knowing $p$; the case analysis only determines which of the two
guarantees holds.

\paragraph{Bernoulli Errors.}
The reduction of~\cite{EPRINT:AGNTV26} is restricted to Bernoulli
errors on the decoding side, and a guarantee of success on average
over such errors does not in general amplify on a fixed received
word.
Our worst-case theorem also covers this error distribution, with a
stronger decoding guarantee and with Bernoulli noise on the dual
side.
We derive this case by replacing the error advice with efficient
sampling.

Fix $A$ and sample $e\leftarrow\Ber(\eta)^m$.
We call an error of bounded weight bad if the worst-case decoding
alternative fails for it.
If the decoder fails with non-negligible probability on average,
beyond the tail probability $\Pr[\wt(e)>W]$, then bad errors must
have non-negligible density.
For each bad error, \cref{thm:lpn-reduction} gives an efficient
test $\cD(\cdot;A,e)$ with a guaranteed distinguishing advantage.

We therefore sample candidate errors and test their associated
distinguishers.
Since we know $A$, we can generate samples both of $r^TA$ and of
$U_n$.
Standard estimation then lets us identify a useful test among the
sampled candidates, and we still obtain a distinguishing gap after
accounting for the errors in the search and in the estimation.
This gives an efficient distinguisher that uses only $A$.
If no such distinguisher exists, then the decoder succeeds with
overwhelming probability over Bernoulli errors, apart from the
weight tail.
The quantitative statement in \cref{cor:lpn-bernoulli-errors}
bounds these losses, using the worst-case theorem as a black box.

\section{Preliminaries}
\label{sec:preliminaries}

For an integer $m\geq0$, write $[m]:=\{1,\ldots,m\}$.
For a finite nonempty set $\Omega$, let $U_\Omega$ denote the uniform
distribution on $\Omega$.
We write $\omega\leftarrow\Omega$ to denote a uniformly sampled
element $\omega$ of $\Omega$.
For $0\leq\beta\leq1$, the distribution $\Ber(\beta)$
assigns probability $\beta$ to $1$ and probability $1-\beta$ to $0$.
For an integer $k\geq0$, the distribution
$\Ber(\beta)^k$ consists of $k$ independent samples.
For a vector $B=(B_1,\ldots,B_m)$ and a set $S\subseteq[m]$, write
$B_S:=(B_i)_{i\in S}$, with coordinates ordered by increasing index.
We use the same ordering when indexing a sample from
$\Ber(\beta)^{|S|}$ by $S$.
In a tuple such as $(U_\Omega,\Ber(\beta)^k)$, the
components are sampled independently.

We write general groups multiplicatively, with identity $1_G$, and
use additive notation, with identity $0_G$, in statements about
abelian groups.
For $g\in G$, write $\langle g\rangle$ for the cyclic subgroup
generated by $g$.
Empty products and sums equal the corresponding identity.
The operation $\oplus$ denotes addition modulo two, or bitwise XOR
on bit strings, and an empty XOR equals $0$.

A \emph{distinguisher} is a possibly randomized algorithm with output
in $\zo$.
For random variables $Z_0,Z_1$ over a common domain and a
distinguisher $D$ on that domain, define its
\emph{distinguishing advantage} by
\[
  \Adv_D(Z_0,Z_1)
  :=
  \left|\Pr[D(Z_0)=1]-\Pr[D(Z_1)=1]\right|.
\]
In proofs, we also use the \emph{signed advantage}
\[
  \Adv^{+}_D(Z_0,Z_1)
  :=
  \Pr[D(Z_0)=1]-\Pr[D(Z_1)=1],
\]
so that
$\Adv_D(Z_0,Z_1)
 =|\Adv^{+}_D(Z_0,Z_1)|$.
We identify a random variable with its distribution in this notation.
All probabilities include the internal randomness of the
distinguisher, which is independent of its input.
For each fixed pair of distributions, fixing the random coins
appropriately preserves or increases distinguishing advantage.
Thus, in the non-uniform setting, distinguishers may be assumed
deterministic without loss of generality.
We nevertheless allow randomized distinguishers to describe the
transformations below.

For distributions $P,Q$ on a finite set $\Omega$, their
\emph{statistical distance} is
\[
  \SD(P,Q):=\frac12\sum_{x\in\Omega}|P(x)-Q(x)|.
\]
Equivalently, $\SD(P,Q)=\max_D\Adv_D(P,Q)$, where the maximum
ranges over all distinguishers without a computational restriction.

We write $\F_2$ for the field with two elements and $U_n$ for
the uniform distribution on $\F_2^n$.
For a binary vector $v$, let $\wt(v)$ denote its
Hamming weight and $\Supp(v)$ its set of nonzero
coordinates.
All vector and matrix arithmetic in the LPN section is over
$\F_2$.
In particular, addition and subtraction coincide, though we sometimes use minus
signs.

We use $\poly$ and $\negl$ for unspecified polynomially bounded
and negligible functions, respectively.
A function is negligible if it is eventually smaller than the
inverse of every positive polynomial.

Computational statements are interpreted for distribution ensembles
indexed by an implicit security parameter, with polynomially bounded
dimensions and advice lengths.
We write $Z_0\cind[\eta] Z_1$ if every non-uniform polynomial-size
circuit family has distinguishing advantage at most $\eta$, for all
sufficiently large values of the security parameter, in distinguishing between the corresponding distributions from the ensembles $Z_0$ and $Z_1$.
Public parameters and specified advice may be hardwired into these
circuits.

\begin{lemma}[XOR of Independent Bernoulli Bits]
\label{lem:bernoulli-xor}
Let $k\geq0$ and let
$B_i\leftarrow\Ber(\beta_i)$, for $i\in[k]$, be
independent, where $0\leq\beta_i\leq1$.
Then
\[
  \bigoplus_{i=1}^k B_i
  \sim
  \Ber\!\left(
    \frac{1-\prod_{i=1}^k(1-2\beta_i)}{2}
  \right).
\]
In particular, if $\beta_i=\beta$ for every $i\in[k]$, then
\[
  \bigoplus_{i=1}^k B_i
  \sim
  \Ber\!\left(\frac{1-(1-2\beta)^k}{2}\right).
\]
\end{lemma}

\begin{proof}
Let $B:=\bigoplus_{i=1}^k B_i$.
Independence gives
\[
  \E[(-1)^B]
  =
  \prod_{i=1}^k\E[(-1)^{B_i}]
  =
  \prod_{i=1}^k(1-2\beta_i).
\]
The claim follows from
$\Pr[B=1]=(1-\E[(-1)^B])/2$.
\end{proof}

\section{Bernoulli Perturbations in Finite Groups}
\label{sec:bernoulli-perturbations}

We show that pseudorandomness can be transferred from a
Bernoulli-perturbed distribution to the original distribution, with a
loss determined by the Bernoulli parameter.
We extend the statistical smoothing technique of Yu and
Zhang~\cite{C:YuZha21} to computational indistinguishability.
For reference, \cref{lem:statistical-bernoulli}
recalls the core statistical bound and its short proof.

The main challenge is to efficiently transform any distinguisher
for the original distribution into a distinguisher for the
perturbed distribution, while obtaining the same advantage
guarantee as in the statistical setting.

We first establish the bound for arbitrary finite groups in
\cref{subsec:general-groups}.
In \cref{subsec:order-two}, we give a more direct and explicit
transformation for perturbations by elements of order at most two.
This includes bitwise XOR, the setting relevant to LPN.

\subsection{General Finite Groups}
\label{subsec:general-groups}

We first consider removing a single Bernoulli perturbation.

\begin{theorem}[Removing a Bernoulli Perturbation]
\label{thm:bernoulli-removal}
Let $G$ be a finite group, let $X$ be a $G$-valued random variable,
and fix $g\in G$. Let $0\leq\beta<1/2$, sample
$B\leftarrow\Ber(\beta)$ independently of $X$, and set
$Y:=Xg^B$.
For every distinguisher $D$ on $G$, there exists
$h\in\langle g\rangle$ such that the translated distinguisher
$D_h(y):=D(yh)$ satisfies
\[
  \Adv_{D_h}(Y,U_G)
  \geq
  (1-2\beta)\Adv_D(X,U_G).
\]
\end{theorem}

\begin{proof}
Let $d$ be the order of $g$. For every integer $j\geq0$, define
\[
  a_j:=\Adv^{+}_D(Xg^j,U_G).
\]
Since $g^d=1_G$, the sequence $(a_j)_{j\geq0}$ is $d$-periodic.
Choose $j^\star\in\{0,\ldots,d-1\}$ maximizing $|a_j|$, and set
$h:=g^{j^\star}$.
In particular, periodicity gives
$|a_{j^\star+1}|\leq|a_{j^\star}|$, including when $j^\star=d-1$.

Right translation preserves the uniform distribution. Substituting
the definition of $D_h$ and conditioning on $B$, we obtain
\begin{align*}
  \Adv^{+}_{D_h}(Y,U_G)
  &=\Pr[D(Yh)=1]-\Pr[D(U_Gh)=1]\\
  &=(1-\beta)\Pr[D(Xg^{j^\star})=1]\\
  &\qquad+\beta\Pr[D(Xg^{j^\star+1})=1]
       -\Pr[D(U_G)=1]\\
  &=(1-\beta)\Adv^{+}_D(Xg^{j^\star},U_G)
       +\beta\Adv^{+}_D(Xg^{j^\star+1},U_G)\\
  &=(1-\beta)a_{j^\star}+\beta a_{j^\star+1}.
\end{align*}
Taking absolute values and using the choice of $j^\star$ gives
\begin{align*}
  \Adv_{D_h}(Y,U_G)
  &=\left|(1-\beta)a_{j^\star}+\beta a_{j^\star+1}\right|\\
  &\geq(1-\beta)|a_{j^\star}|-\beta|a_{j^\star+1}|\\
  &\geq(1-2\beta)|a_{j^\star}|\\
  &\geq(1-2\beta)|a_0|\\
  &=(1-2\beta)\Adv_D(X,U_G).
\end{align*}
\end{proof}

\begin{remark}[Optimality]
\label{rem:bernoulli-optimality}
The factor $1-2\beta$ in \cref{thm:bernoulli-removal} is
optimal in general. Indeed, take a group of order two, let $g$ be its
nonidentity element, and let $X=1_G$ deterministically.
The maximum distinguishing advantages of $X$ and $Xg^B$ against
uniform are $1/2$ and $(1-2\beta)/2$, respectively.
At $\beta=1/2$, the perturbed distribution is uniform even though
$X$ is deterministic.
\end{remark}

\begin{remark}[Public Perturbations]
\label{rem:public-perturbations}
The same bound holds for a public random element $\Gamma\in G$,
possibly correlated with $X$, when $B$ is independent of $(\Gamma,X)$.
For any distinguisher $D$ receiving the public element and the sample,
there is a single exponent $j^\star$ such that
$D^\star(\gamma,y):=D(\gamma,y\gamma^{j^\star})$ satisfies
\[
  \Adv_{D^\star}
    \bigl((\Gamma,X\Gamma^B),(\Gamma,U_G)\bigr)
  \geq
  (1-2\beta)\Adv_D
    \bigl((\Gamma,X),(\Gamma,U_G)\bigr),
\]
where $U_G$ is independent of $\Gamma$.
The proof applies to the joint distributions using the common
period $|G|$, since $\gamma^{|G|}=1_G$ for every $\gamma\in G$.
\end{remark}

\begin{remark}[A Uniform Variant]
\label{rem:uniform-bernoulli}
The proof above is non-uniform: the maximizing index $j^\star$
is used as advice.
To obtain a uniform variant, suppose that $N:=|G|$ is known
and that group operations and sampling are efficient.
There is no need to compute the order of $g$: since $g^N=1_G$,
we can use $N$ as a period.
For polynomially bounded $N$, we can enumerate the possible
indices and estimate their advantages (up to a small slack).
In fact, even when $N$ is exponentially large, binary search
suffices: the proof only needs an index $j$ satisfying
$|a_j|\geq|a_0|$ and $|a_{j+1}|\leq|a_j|$, where
$a_j=\Adv_D^+(Xg^j,U_G)$.
Start with $L=0$ and $R=N$, and maintain
$|a_L|\geq|a_0|\geq|a_R|$.
At a midpoint $j$, if $|a_j|<|a_0|$, set $R=j$.
Otherwise, return $j$ if $|a_{j+1}|\leq|a_j|$, and set $L=j+1$
if this inequality fails.
When $R=L+1$, return $L$.
This uses $O(1+\log N)$ evaluations; estimating the advantages
again incurs a small additive loss.
\end{remark}

We next iterate the single-perturbation statement.

\begin{corollary}[Removing Multiple Bernoulli Perturbations]
\label{cor:bernoulli-iteration}
Let $G$ be a finite group, let $X$ be a $G$-valued random variable,
and fix $g_1,\ldots,g_k\in G$, where $k\geq0$.
Let $0\leq\beta<1/2$, and let
$B_1,\ldots,B_k\leftarrow\Ber(\beta)$ be mutually
independent and independent of $X$. Set
\[
  Y:=Xg_1^{B_1}\cdots g_k^{B_k}.
\]
For every distinguisher $D$ on $G$, there exists $h\in G$ such that
the translated distinguisher $D_h(y):=D(yh)$ satisfies
\[
  \Adv_{D_h}(Y,U_G)
  \geq
  (1-2\beta)^k\Adv_D(X,U_G).
\]
\end{corollary}

\begin{proof}
Set $X_0:=X$ and
$X_i:=Xg_1^{B_1}\cdots g_i^{B_i}$ for $i\in[k]$.
Starting with $D_0:=D$, apply
\cref{thm:bernoulli-removal} successively to obtain elements
$h_i\in\langle g_i\rangle$ and distinguishers
$D_i(y):=D_{i-1}(yh_i)$ satisfying
\[
  \Adv_{D_i}(X_i,U_G)
  \geq
  (1-2\beta)\Adv_{D_{i-1}}(X_{i-1},U_G).
\]
Iterating these inequalities proves the claim, since
$D_k(y)=D(yh_k\cdots h_1)$, so we may take $h:=h_k\cdots h_1$.
\end{proof}

\Cref{cor:bernoulli-iteration} transfers pseudorandomness from the
perturbed element to the original one. We may then multiply back
the perturbations using fresh coefficients and reveal those
coefficients, since applying the same operation to a uniform element
leaves it uniform and independent of the reveal.

\begin{corollary}[Exposing a Suffix of Bernoulli Coefficients]
\label{cor:bernoulli-suffix-exposure}
Let $G$ be a finite group, let $X$ be a $G$-valued random variable,
and fix $g_1,\ldots,g_k\in G$, where $k\geq0$.
Let $0\leq\beta<1/2$, sample
$B_{[k]}=(B_1,\ldots,B_k)\leftarrow\Ber(\beta)^k$
independently of $X$, and set
$Y:=Xg_1^{B_1}\cdots g_k^{B_k}$.
For every distinguisher $D$ on $G\times\zo^k$, there exists
$h\in G$ such that the following holds.
On input $y\in G$, sample a fresh independent copy
$B'_{[k]}=(B'_1,\ldots,B'_k)\leftarrow\Ber(\beta)^k$
and define
\[
  \widetilde D(y)
  :=
  D\left(yh g_1^{B'_1}\cdots g_k^{B'_k},\,B'_{[k]}\right).
\]
Then
\[
  \Adv_{\widetilde D}(Y,U_G)
  \geq
  (1-2\beta)^k
  \Adv_D
    \bigl((Xg_1^{B_1}\cdots g_k^{B_k},B_{[k]}),
          (U_G,\Ber(\beta)^k)\bigr).
\]
\end{corollary}

\begin{proof}
Let $D^{\mathrm{res}}$ multiply back fresh perturbations and reveal
their coefficients:
\[
  D^{\mathrm{res}}(x)
  :=
  D\left(xg_1^{B'_1}\cdots g_k^{B'_k},\,B'_{[k]}\right),
\]
using a fresh $B'_{[k]}\leftarrow\Ber(\beta)^k$
independently of its input.
On input $X$, this produces the real joint distribution seen by $D$.
On input $U_G$, the group element remains uniform even conditioned
on the revealed coefficients. Hence
\[
  \Adv^{+}_{D^{\mathrm{res}}}(X,U_G)
  =
  \Adv^{+}_D
    \bigl((Xg_1^{B_1}\cdots g_k^{B_k},B_{[k]}),
          (U_G,\Ber(\beta)^k)\bigr).
\]
Apply \cref{cor:bernoulli-iteration} to $D^{\mathrm{res}}$.
It gives a translation $h$ with the required advantage, and the
resulting test is precisely $\widetilde D$, since
$D^{\mathrm{res}}(yh)
 =D(yh g_1^{B'_1}\cdots g_k^{B'_k},B'_{[k]})$.
\end{proof}

In an abelian group, we may reorder the summands so that any chosen
$k$-subset appears at the end. Applying the preceding
suffix-exposure corollary then exposes the corresponding
coefficients. We use additive notation, which is conventional for
abelian groups, to distinguish this setting from that of general
groups.

\begin{corollary}[Exposing a Subset of Bernoulli Coefficients]
\label{cor:bernoulli-exposure}
Let $G$ be a finite abelian group, let $X$ be a $G$-valued random
variable, and fix $g_1,\ldots,g_m\in G$, where $m\geq0$.
Let $0\leq\beta<1/2$, and let
$B_1,\ldots,B_m\leftarrow\Ber(\beta)$ be mutually
independent and independent of $X$. Set
\[
  Y:=X+\sum_{i=1}^m B_i g_i.
\]
Fix a set $S\subseteq[m]$ of size $k$, and write
$B_S:=(B_i)_{i\in S}$.
For every distinguisher $D$ on $G\times\zo^k$, there exists
$h\in G$ such that the following holds.
On input $y\in G$, sample a fresh independent copy
$B'_S=(B'_i)_{i\in S}\leftarrow\Ber(\beta)^k$
and define
\[
  \widetilde D(y)
  :=
  D\left(y+h+\sum_{i\in S}B'_i g_i,\,B'_S\right).
\]
Then
\[
  \Adv_{\widetilde D}(Y,U_G)
  \geq
  (1-2\beta)^k
  \Adv_D
    \Bigl(\Bigl(X+\sum_{i=1}^m B_i g_i,B_S\Bigr),
          (U_G,\Ber(\beta)^k)\Bigr).
\]
\end{corollary}

\begin{proof}
Set $Z:=X+\sum_{i\notin S}B_i g_i$.
Commutativity gives $Y=Z+\sum_{i\in S}B_i g_i$, and $Z$ is
independent of $B_S$.
Apply \cref{cor:bernoulli-suffix-exposure}, written additively,
to $Z$ and the $k$ summands indexed by $S$, ordered by increasing
index.
\end{proof}

\subsection{Order-Two Perturbations}
\label{subsec:order-two}

When the perturbing elements have order at most two, an explicit
randomized transformation achieves the same factor.
For example, for any $n\geq1$, the group $(\zo^n,\oplus)$ of
$n$-bit strings under bitwise XOR has this property:
$g\oplus g=0^n$ for every $g\in\zo^n$.

\begin{lemma}[Explicit Transformation for an Order-Two Perturbation]
\label{lem:bernoulli-involution}
Let $G$ be a finite group, let $X$ be a $G$-valued random variable,
and fix $g\in G$ satisfying $g^2=1_G$.
Let $0\leq\beta<1/2$, sample
$B\leftarrow\Ber(\beta)$ independently of $X$, and set
$Y:=Xg^B$.
For any distinguisher $D$ on $G$, define $\widehat D$ as follows:
on input $y\in G$, sample
$B'\leftarrow\Ber(\beta)$ independently and output
\[
  \widehat D(y):=D(yg^{B'})\oplus B'.
\]
Then
\[
  \Adv_{\widehat D}(Y,U_G)
  =
  (1-2\beta)\Adv_D(X,U_G).
\]
\end{lemma}

\begin{proof}
By construction,
\[
  \Pr[\widehat D(Y)=1]
  =(1-\beta)\Pr[D(Y)=1]
  +\beta\bigl(1-\Pr[D(Yg)=1]\bigr).
\]
The definition of $Y$ and the identity $g^2=1_G$ give
\begin{align*}
  \Pr[D(Y)=1]
  &=(1-\beta)\Pr[D(X)=1]+\beta\Pr[D(Xg)=1],\\
  \Pr[D(Yg)=1]
  &=(1-\beta)\Pr[D(Xg)=1]+\beta\Pr[D(X)=1].
\end{align*}
Substituting and cancelling terms yields
\[
  \Pr[\widehat D(Y)=1]
  =\beta+(1-2\beta)\Pr[D(X)=1].
\]
Similarly, translation invariance of $U_G$ gives
\[
  \Pr[\widehat D(U_G)=1]
  =\beta+(1-2\beta)\Pr[D(U_G)=1].
\]
Subtracting gives
\[
  \Adv^{+}_{\widehat D}(Y,U_G)
  =(1-2\beta)\Adv^{+}_D(X,U_G).
\]
Taking absolute values proves the stated equality.
\end{proof}

\begin{corollary}[Explicit Transformation for Multiple Order-Two Perturbations]
\label{cor:bernoulli-involution-iteration}
Let $G$ be a finite group, let $X$ be a $G$-valued random variable,
and fix $g_1,\ldots,g_k\in G$, where $k\geq0$ and
$g_i^2=1_G$ for every $i\in[k]$.
Let $0\leq\beta<1/2$, and let
$B_1,\ldots,B_k\leftarrow\Ber(\beta)$ be mutually
independent and independent of $X$. Set
\[
  Y:=Xg_1^{B_1}\cdots g_k^{B_k}.
\]
For any distinguisher $D$ on $G$, define $\widehat D$ as follows:
on input $y\in G$, sample independent bits
$B'_1,\ldots,B'_k\leftarrow\Ber(\beta)$
independently of the input and output
\[
  \widehat D(y)
  :=
  D\left(yg_k^{B'_k}\cdots g_1^{B'_1}\right)
  \oplus\bigoplus_{i=1}^k B'_i.
\]
Then
\[
  \Adv_{\widehat D}(Y,U_G)
  =
  (1-2\beta)^k\Adv_D(X,U_G).
\]
\end{corollary}

\begin{proof}
Set $X_0:=X$ and
$X_i:=Xg_1^{B_1}\cdots g_i^{B_i}$ for $i\in[k]$.
Starting with $D_0:=D$, apply
\cref{lem:bernoulli-involution} successively, defining
\[
  D_i(y):=D_{i-1}(yg_i^{B'_i})\oplus B'_i,
  \qquad B'_i\leftarrow\Ber(\beta)
\]
with fresh independent coins at each step.
Since $X_i=X_{i-1}g_i^{B_i}$ and $B_i$ is independent of
$X_{i-1}$, the equality stated in
\cref{lem:bernoulli-involution} gives
\[
  \Adv_{D_i}(X_i,U_G)
  =
  (1-2\beta)\Adv_{D_{i-1}}(X_{i-1},U_G).
\]
Expanding the recursion gives $D_k=\widehat D$.
In particular, the correcting factors appear in reverse order.
Iterating these equalities proves the claim.
\end{proof}

\begin{corollary}[Explicit Exposure of a Suffix of Bernoulli Coefficients]
\label{cor:bernoulli-involution-suffix-exposure}
Let $G$ be a finite group, let $X$ be a $G$-valued random variable,
and fix $g_1,\ldots,g_k\in G$, where $k\geq0$ and
$g_i^2=1_G$ for every $i\in[k]$.
Let $0\leq\beta<1/2$, sample
$B_{[k]}=(B_1,\ldots,B_k)\leftarrow\Ber(\beta)^k$
independently of $X$, and set
$Y:=Xg_1^{B_1}\cdots g_k^{B_k}$.
For any distinguisher $D$ on $G\times\zo^k$, define
$\widehat D$ as follows: on input $y\in G$, sample two fresh
independent copies
\[
  B'_{[k]}=(B'_1,\ldots,B'_k),\quad
  B''_{[k]}=(B''_1,\ldots,B''_k)
  \leftarrow\Ber(\beta)^k
\]
independently of the input, and output
\[
  \widehat D(y)
  :=
  D\left(yg_k^{B''_k}\cdots g_1^{B''_1}
           g_1^{B'_1}\cdots g_k^{B'_k},\,B'_{[k]}\right)
  \oplus\bigoplus_{i=1}^k B''_i.
\]
Then
\[
  \Adv_{\widehat D}(Y,U_G)
  =
  (1-2\beta)^k
  \Adv_D
    \bigl((Xg_1^{B_1}\cdots g_k^{B_k},B_{[k]}),
          (U_G,\Ber(\beta)^k)\bigr).
\]
\end{corollary}

\begin{proof}
Define the resampling distinguisher
\[
  D^{\mathrm{res}}(x)
  :=
  D\left(xg_1^{B'_1}\cdots g_k^{B'_k},\,B'_{[k]}\right),
\]
using a fresh $B'_{[k]}\leftarrow\Ber(\beta)^k$
independently of its input.
On input $X$, the pair supplied to $D$ has distribution
$(Y,B_{[k]})$, since $B'_{[k]}$ is an independent copy of
$B_{[k]}$.
On input $U_G$, the group element supplied to $D$ is uniform
even conditioned on $B'_{[k]}$, because right multiplication by
the fixed product $g_1^{B'_1}\cdots g_k^{B'_k}$ preserves
uniformity. Hence
\[
  \Adv_{D^{\mathrm{res}}}(X,U_G)
  =
  \Adv_D
    \bigl((Y,B_{[k]}),(U_G,\Ber(\beta)^k)\bigr).
\]
Apply \cref{cor:bernoulli-involution-iteration} to
$D^{\mathrm{res}}$, using the independent copy $B''_{[k]}$ for its
correction coefficients.
Expanding the construction gives precisely $\widehat D$, and the
equality stated in that corollary gives
\[
  \Adv_{\widehat D}(Y,U_G)
  =(1-2\beta)^k\Adv_{D^{\mathrm{res}}}(X,U_G).
\]
Combining these equalities proves the claim.
\end{proof}

As before, commutativity lets us move any selected subset of
summands to the end and apply the suffix statement.

\begin{corollary}[Explicit Exposure of a Subset of Bernoulli Coefficients]
\label{cor:bernoulli-involution-exposure}
Let $G$ be a finite abelian group, let $X$ be a $G$-valued random
variable, and fix $g_1,\ldots,g_m\in G$, where $m\geq0$.
Let $0\leq\beta<1/2$, and let
$B_1,\ldots,B_m\leftarrow\Ber(\beta)$ be mutually
independent and independent of $X$. Set
\[
  Y:=X+\sum_{i=1}^m B_i g_i.
\]
Fix a set $S\subseteq[m]$ of size $k$, assume $2g_i=0_G$ for every
$i\in S$, and write $B_S:=(B_i)_{i\in S}$.
For any distinguisher $D$ on $G\times\zo^k$, define
$\widehat D$ as follows: on input $y\in G$, sample two fresh
independent copies
\[
  B'_S=(B'_i)_{i\in S},\quad B''_S=(B''_i)_{i\in S}
  \leftarrow\Ber(\beta)^k
\]
independently of the input, and output
\[
  \widehat D(y)
  :=
  D\left(y+\sum_{i\in S}(B'_i\oplus B''_i)g_i,\,B'_S\right)
  \oplus\bigoplus_{i\in S}B''_i.
\]
Then
\[
  \Adv_{\widehat D}(Y,U_G)
  =
  (1-2\beta)^k
  \Adv_D
    \Bigl(\Bigl(X+\sum_{i=1}^m B_i g_i,B_S\Bigr),
          (U_G,\Ber(\beta)^k)\Bigr).
\]
\end{corollary}

\begin{proof}
Set $Z:=X+\sum_{i\notin S}B_i g_i$.
Commutativity gives $Y=Z+\sum_{i\in S}B_i g_i$, and $Z$ is
independent of $B_S$.
Apply \cref{cor:bernoulli-involution-suffix-exposure},
written additively, to $Z$ and the $k$ summands indexed by $S$,
ordered by increasing index.
Its construction is precisely $\widehat D$, since commutativity
and $2g_i=0_G$ for $i\in S$ give
\[
  y+\sum_{i\in S}B''_i g_i+\sum_{i\in S}B'_i g_i
  =
  y+\sum_{i\in S}(B'_i\oplus B''_i)g_i.
\]
\end{proof}

\section{Application to LPN with Worst-Case Errors}
\label{sec:lpn}

We use the Bernoulli perturbation bounds to show that an average-case LPN solver yields one of two outcomes for a fixed
linear code: a list decoder for worst-case errors of bounded
Hamming weight, or a distinguisher for Bernoulli syndromes. We start by defining some of these terms.

\begin{remark}[Syndromes and Noisy Dual Codewords]
\label{rem:syndrome-dual-lpn}
The syndrome problem can be viewed as a decision-LPN problem for
the dual code~\cite{EPRINT:AGNTV26}.
Fix a public full-column-rank matrix $A\in\F_2^{m\times n}$.
Let $C:=\operatorname{im}(A)$, and choose a full-rank generator
matrix $B\in\F_2^{m\times(m-n)}$ for
$C^\perp=\ker(A^T)$.
Sample $r\leftarrow\Ber(\theta)^m$, where $0\leq\theta<1/2$,
and independently sample $q\leftarrow\F_2^{m-n}$.
A noisy dual codeword $v:=Bq+r$ satisfies
\[
  A^Tv=A^T(Bq+r)=A^Tr,
\]
while $A^TU_m$ is distributed as $U_n$.
Thus a syndrome distinguisher gives a noisy-dual-codeword
distinguisher with the same advantage.

Conversely, given a syndrome $x\in\F_2^n$, find any
$v_0\in\F_2^m$ satisfying $A^Tv_0=x$ and output $v_0+Bq$
for fresh uniform $q\leftarrow\F_2^{m-n}$.
The output is uniform on the coset $\{v:A^Tv=x\}$.
For $x$ distributed as $A^Tr$, its distribution is exactly
that of $Bq+r$; for $x$ distributed as $U_n$, it is uniform
on $\F_2^m$.
This gives the reverse distinguisher transformation with the same
advantage. Both transformations are efficient, using Gaussian
elimination to compute $B$ and solve for $v_0$.
We identify the row syndrome $r^TA$ with its transpose $A^Tr$
when using this equivalence.
\end{remark}

\begin{definition}[Average-Case LPN Solver]
\label{def:average-lpn-solver}
Let $n,m\geq1$, let $0\leq\eta<1/2$, and let
$0<\varepsilon\leq1$.
An algorithm $\cA$ outputting vectors in $\F_2^n$ is
an \emph{average-case $(n,m,\eta)$-LPN solver with success
probability $\varepsilon$} if the following guarantee holds for
every specified rate $0\leq\sigma\leq\eta$.
Sample
\[
  M\leftarrow\F_2^{m\times n},
  \qquad
  u\leftarrow U_n,
  \qquad
  v\leftarrow\Ber(\sigma)^m
\]
independently. Then
\[
  \Pr\bigl[\cA(M,Mu+v,\sigma)=u\bigr]
  \geq\varepsilon.
\]
\end{definition}

Allowing every specified noise rate up to the threshold $\eta$ is
without loss of generality.
Given a solver guaranteed to work at rate $\eta$, one can construct
a solver as in \cref{def:average-lpn-solver}: on input with known noise rate
$\sigma\leq\eta$, add independent
\[
  \Ber\!\left(\frac{\eta-\sigma}{1-2\sigma}\right)
\]
noise to each coordinate of the received vector and invoke the original solver.
The resulting errors are independent
$\Ber(\eta)$ bits (see \cref{lem:bernoulli-xor}), so
the recovery probability is preserved.

\medskip
The following theorem constructs a list decoder and a syndrome
distinguisher from an average-case LPN solver.
The same two algorithms work for every matrix $A$ and error
vector $e$ in the stated range: either the decoder, given
$y=As+e$, includes the secret $s$ in a short output list with
high probability, or the distinguisher separates Bernoulli
syndromes from uniform.

We remark that, for $y=As+e$, the decoding success conditions (as also stated in Yu and
Zhang~\cite{C:YuZha21} and Aggarwal et~al.~\cite{EPRINT:AGNTV26})
are publicly testable requirements on $\wt(y-As')$.
These tests can be applied to the candidates in our list.
In particular, choosing a candidate $s'$ that minimizes
$\wt(y-As')$ gives $\wt(y-As')\leq\wt(e)$ whenever the list
contains $s$.

\begin{theorem}[Worst-Case List Decoding or Syndrome Distinguishing]
\label{thm:lpn-reduction}
Let $m,n,t\geq1$ be integers, let $0<\tau,\theta<1/2$, and let
$0<\varepsilon\leq1$.
Suppose $\cA$ is an average-case $(n,t,\tau)$-LPN solver with
success probability $\varepsilon$. Set
\[
  W:=\min\left\{m,\left\lfloor
      \frac{\log(1-2\tau)}{\log(1-2\theta)}
    \right\rfloor\right\},
  \qquad
  \ell:=\left\lceil\frac{2n\ln 2}{\varepsilon}\right\rceil.
\]
There exist randomized algorithms $\cS$ and $\cD$, depending only
on $\cA$ and the parameters above, such that, for every
$A\in\F_2^{m\times n}$ and $e\in\F_2^m$ of weight $w\leq W$,
at least one of the following holds.
\begin{enumerate}
  \item \emph{Worst-Case List Decoding.}
  For every secret $s\in\F_2^n$, on input $y=As+e$, the decoder
  $\cS(y;\,A)$ returns a list $\cL$ of at most $(W+1)\ell$
  vectors in $\F_2^n$ such that
  \[
    \Pr[s\in\cL]\geq1-2^{-n}.
  \]
  The probability is over the decoder's internal randomness,
  including that of its calls to $\cA$.

  \item \emph{Syndrome Distinguishing with Advice.}
  Given the error vector $e$ as advice, the distinguisher
  $\cD(\cdot;\,A,e)$ satisfies, for
  $r\leftarrow\Ber(\theta)^m$,
  \[
    \Adv_{\cD(\cdot;\,A,e)}
      (r^T A,U_n)
    \geq
    \frac{\varepsilon(1-2\theta)^w}{2t}
    \geq
    \frac{\varepsilon(1-2\tau)}{2t}.
  \]
\end{enumerate}
The decoder makes $(W+1)\ell$ calls to $\cA$ and uses
$O((W+1)\ell\,tmn)$ additional operations.
The distinguisher makes one call to $\cA$ and uses $O(tmn)$
additional operations.
\end{theorem}

The parameters $n,t,\tau,\varepsilon$ are supplied by the
average-case solver.
The parameter $m$ specifies the length of the worst-case noisy
codeword, while $\theta$ is a free choice controlling the density
of the random row combinations: each syndrome uses $m\theta$
rows on average.
Smaller $\theta$ allows a larger error bound $W$, but produces
sparser syndromes that may be easier to distinguish.
Choosing $m$ and $\theta$ therefore determines the worst-case
decoding problem and its accompanying syndrome problem.

\begin{remark}[The Role of the Error Advice]
\label{rem:error-advice}
The error advice allows the theorem to address arbitrary worst-case
errors without a procedure for finding them.
If an efficient sampler produces bad error vectors with sufficient
probability, sampling and testing can replace this advice, as
\cref{cor:lpn-bernoulli-errors} illustrates for Bernoulli errors.
\end{remark}

\begin{corollary}[Worst-Case Codes with Bernoulli Errors]
\label{cor:lpn-bernoulli-errors}
Let $m,n,t\geq1$ be integers, let $0<\tau,\theta<1/2$, and let
$0<\varepsilon\leq1$.
Let $\cA$ be an average-case $(n,t,\tau)$-LPN solver with success
probability $\varepsilon$.
Fix $0\leq\eta<1/2$ and $0<\gamma<1$. Set
\[
  W:=\min\left\{m,\left\lfloor
      \frac{\log(1-2\tau)}{\log(1-2\theta)}
    \right\rfloor\right\},
  \qquad
  \ell:=\left\lceil\frac{2n\ln 2}{\varepsilon}\right\rceil,
\]
and let
\[
  \nu:=\Pr_{e\leftarrow\Ber(\eta)^m}[\wt(e)>W].
\]
There exist randomized algorithms $\cS$ and $\cD_{\mathrm{Ber}}$,
depending only on $\cA$ and the parameters above, such that, for every
$A\in\F_2^{m\times n}$, at least one of the following holds.
\begin{enumerate}
  \item \emph{List Decoding for Bernoulli Errors.}
  For every secret $s\in\F_2^n$, the decoder $\cS(As+e;\,A)$
  returns a list $\cL$ of at most $(W+1)\ell$ vectors such that
  \[
    \Pr[s\in\cL]\geq1-2^{-n}-\nu-\gamma,
  \]
  where the probability is over $e\leftarrow\Ber(\eta)^m$ and
  the decoder's internal randomness.

  \item \emph{Syndrome Distinguishing.}
  For $r\leftarrow\Ber(\theta)^m$, the distinguisher satisfies
  \[
    \Adv_{\cD_{\mathrm{Ber}}(\cdot;\,A)}(r^T A,U_n)
    \geq\frac{\varepsilon(1-2\theta)^W}{2t}-\gamma
    \geq\frac{\varepsilon(1-2\tau)}{2t}-\gamma.
  \]
\end{enumerate}
The decoder makes $(W+1)\ell$ calls to $\cA$ and uses
$O((W+1)\ell\,tmn)$ additional operations.
Each evaluation of $\cD_{\mathrm{Ber}}$ makes
$O(\gamma^{-3}\log^2(2/\gamma))$ calls to $\cA$ and uses
$O(tmn\,\gamma^{-3}\log^2(2/\gamma))$ additional operations.
\end{corollary}

The term $\nu$ accounts for errors of weight exceeding $W$.
For any fixed $c>0$, if $W\geq(1+c)\eta m$, a Chernoff bound gives
\[
  \nu\leq
  \exp\!\left(-\frac{c^2}{2+c}\,\eta m\right).
\]
Thus a fixed multiplicative margin above the expected error
weight makes this tail negligible in $n$ whenever
$\eta m=\omega(\log n)$.

The slackness parameter $\gamma$ controls a time--accuracy tradeoff:
smaller $\gamma$ improves the decoding and distinguishing guarantees
at the cost of more sampling by the distinguisher.

\subsection{Proofs}
\label{sec:lpn-proofs}

We prove the theorem by randomizing the input with a matrix
of independent Bernoulli bits.
The central technical statement we will use is the following syndrome--parity lemma below, which is a computational counterpart of
the statistical joint-smoothing argument of Yu and
Zhang~\cite{C:YuZha21}. The decoder-or-distinguisher framework follows
Aggarwal et~al.~\cite{EPRINT:AGNTV26}.

For a fixed matrix $A\in\F_2^{m\times n}$, an error vector
$e\in\F_2^m$, and
$r\leftarrow\Ber(\theta)^m$ with
$0\leq\theta<1/2$, set
\[
  w:=\wt(e),
  \qquad
  \tau_w:=\frac{1-(1-2\theta)^w}{2}.
\]
The error parity $r^T e$ has distribution
$\Ber(\tau_w)$ (see \cref{lem:bernoulli-xor}).
We show that pseudorandomness of $r^T A$ also controls its
correlation with this parity: for every $\delta\geq0$,
\[
  r^T A\cind[\delta] U_n
  \quad\Longrightarrow\quad
  (r^T A,r^T e)
  \cind[\delta/(1-2\theta)^w]
  \bigl(U_n,\Ber(\tau_w)\bigr).
\]
The following lemma gives the explicit distinguisher transformation
behind this implication.

\begin{lemma}[Decoupling a Syndrome and an Error Parity]
\label{lem:lpn-parity}
Let $m,n\geq1$, fix $A\in\F_2^{m\times n}$ and
$e\in\F_2^m$, and let $0\leq\theta<1/2$.
Set
\[
  w:=\wt(e),
  \qquad
  \tau_w:=\frac{1-(1-2\theta)^w}{2},
\]
and sample $r\leftarrow\Ber(\theta)^m$.
There is a uniform transformation that, given $A,e,\theta$ and
oracle access to any distinguisher $D$ on
$\F_2^n\times\F_2$, implements a distinguisher
$\widetilde D$ satisfying
\[
  \Adv_{\widetilde D}(r^T A,U_n)
  =
  (1-2\theta)^w
  \Adv_D
    \bigl((r^T A,r^T e),(U_n,\Ber(\tau_w))\bigr).
\]
Each evaluation of $\widetilde D$ uses one call to $D$ and
$O(mn)$ additional operations.
\end{lemma}

\begin{proof}
Let $S:=\Supp(e)$, write $r_S:=(r_i)_{i\in S}$,
and let $A_i$ be the $i$th row of $A$.
Then
\[
  r^T A=\sum_{i=1}^m r_i A_i,
  \qquad
  r^T e=\bigoplus_{i\in S}r_i
  \sim\Ber(\tau_w),
\]
where the distributional identity follows from
\cref{lem:bernoulli-xor}.

First, we turn $D$ into a distinguisher for
\[
  (r^T A,r_S)
  \quad\text{versus}\quad
  \bigl(U_n,\Ber(\theta)^w\bigr).
\]
For $x\in\F_2^n$ and a bit vector
$v_S=(v_i)_{i\in S}$, define
\[
  D^\oplus(x,v_S)
  :=
  D\left(x,\bigoplus_{i\in S}v_i\right).
\]
On input $(r^T A,r_S)$, this test passes $(r^T A,r^T e)$ to $D$.
On input from $(U_n,\Ber(\theta)^w)$, it passes
$(U_n,\Ber(\tau_w))$ to $D$, since the parity has
the distribution established above and is independent of $U_n$.
Thus
\[
  \Adv_{D^\oplus}
    \bigl((r^T A,r_S),(U_n,\Ber(\theta)^w)\bigr)
  =
  \Adv_D
    \bigl((r^T A,r^T e),(U_n,\Ber(\tau_w))\bigr).
\]

Second, apply \cref{cor:bernoulli-involution-exposure} to
$D^\oplus$ in
the additive group $\F_2^n$, with initial random variable
$X=0$, perturbing elements $A_1,\ldots,A_m$, rate $\beta=\theta$,
and the subset $S$ of size $w$.
The corollary gives a distinguisher $\widetilde D$ satisfying
\[
  \Adv_{\widetilde D}(r^T A,U_n)
  =
  (1-2\theta)^w
  \Adv_{D^\oplus}
    \bigl((r^T A,r_S),(U_n,\Ber(\theta)^w)\bigr).
\]
Combining the two advantage identities proves the claimed equality.

Explicitly, on input $x$, the construction samples independent
vectors $\rho,\sigma\in\F_2^m$ that are
zero outside $S$ and have independent
$\Ber(\theta)$ coordinates on $S$, and outputs
\begin{equation}
  \widetilde D(x)
  :=
  D\bigl(x+(\rho+\sigma)^T A,\,\rho^T e\bigr)
  \oplus \sigma^T e.
  \label{eq:lpn-parity-transform}
\end{equation}

The construction uses only $A,e,\theta$ and oracle access to $D$,
with one call to $D$ and $O(mn)$ additional operations per
evaluation.
\end{proof}

\subsubsection{Proof of \cref{thm:lpn-reduction}}
\label{sec:lpn-proofs-1}
For $j\in\{0,\ldots,W\}$, write
\[
  \tau_j:=\frac{1-(1-2\theta)^j}{2}.
\]
The definition of $W$ ensures that each $\tau_j\leq\tau$.
On input $y$ with public matrix $A$, the decoder $\cS$ starts
with an empty list $\cL$.
For each $j=0,\ldots,W$ (which is a guess for the weight of $e$), it performs $\ell$ independent
trials. In each trial it samples
\[
  R\leftarrow\Ber(\theta)^{t\times m},
  \qquad
  z\leftarrow U_n
\]
independently, where all entries of $R$ are independent, computes
\[
  \widehat u:=\cA\bigl(RA,Ry+(RA)z,\tau_j\bigr),
\]
and appends $\widehat u+z$ to $\cL$.
All trials use fresh randomness, including fresh randomness for
$\cA$. The decoder returns the resulting list.

Fix $A,e$ with $w:=\wt(e)\leq W$, and consider a trial at the
correct guess $j=w$. For any secret $s$, let $y:=As+e$ and
write $u:=s+z$.
The noisy codeword passed to the average-case solver can be
written as
\begin{align*}
  Ry+(RA)z
  &=R(As+e)+(RA)z\\
  &=(RA)s+Re+(RA)z\\
  &=(RA)(s+z)+Re\\
  &=(RA)u+Re.
\end{align*}
The candidate $\widehat u+z$ equals $s$ exactly when
$\widehat u=s+z=u$.
For every fixed $s$, the mask $z\leftarrow U_n$ makes $u=s+z$
uniform and independent of $R$.
Thus an equivalent experiment for the exact-recovery probability
of this trial is to sample
$R\leftarrow\Ber(\theta)^{t\times m}$ and $u\leftarrow U_n$
independently, run
$\cA(RA,(RA)u+Re,\tau_w)$, and test whether its answer equals $u$.
Both the solver's input and this test are determined by
$A,e,R,u$ and the solver's randomness, with no dependence on $s$.
Denote the resulting probability by
\[
  p:=\Pr\bigl[\cA(RA,(RA)u+Re,\tau_w)=u\bigr].
\]
If $p\geq\varepsilon/2$, the $\ell$ independent trials at $j=w$
give
\[
  \Pr[s\notin\cL]
  \leq(1-p)^\ell
  \leq\exp(-\varepsilon\ell/2)
  \leq2^{-n}.
\]
Hence the first alternative holds for every $s$.
Otherwise, $p<\varepsilon/2$, and we construct
$\cD(\cdot;\,A,e)$.

\medskip
Next, we use a hybrid argument to obtain a distinguisher for a
single row together with its error parity.
Let $P$ and $Q$ be the following distributions on
$\F_2^n\times\F_2$:
\[
  P:=(r^T A,r^T e),
  \quad r\leftarrow\Ber(\theta)^m,
  \qquad
  Q:=\bigl(U_n,\Ber(\tau_w)\bigr).
\]
For $i\in\{0,\ldots,t\}$, let $H_i$ be the distribution of a pair
$(M,v)\in\F_2^{t\times n}\times\F_2^t$ obtained by
sampling its first $i$ row--bit pairs independently from $P$ and
the remaining pairs independently from $Q$.

Define a test $C$ on $(M,v)$ as follows.
Sample $u\leftarrow U_n$, compute
\[
  \widehat u:=\cA(M,Mu+v,\tau_w),
\]
and output $1$ exactly when the solver recovers the sampled
secret, namely when $\widehat u=u$.
Let
\[
  q_i:=\Pr_{(M,v)\leftarrow H_i}[C(M,v)=1].
\]
In $H_0$, the solver receives an average-case LPN instance of
noise rate $\tau_w\leq\tau$, so $q_0\geq\varepsilon$.
In $H_t$, we have $(M,v)=(RA,Re)$, and the experiment defining
$p$ gives $q_t=p$.

Define a distinguisher $D$ on a row--bit pair
$(x,a)\in\F_2^n\times\F_2$.
It samples $I\leftarrow[t]$, places $(x,a)$ in row $I$,
samples preceding row--bit pairs independently from $P$ and
subsequent pairs independently from $Q$, and applies $C$ to the
resulting $(M,v)$.
A challenge from $P$ produces $H_I$, whereas a challenge from $Q$
produces $H_{I-1}$.
Hence
\[
  \Adv^{+}_D(Q,P)
  =
  \frac{1}{t}\sum_{i=1}^t(q_{i-1}-q_i)
  =
  \frac{q_0-p}{t}
  >
  \frac{\varepsilon}{2t}.
\]

Finally, apply \cref{lem:lpn-parity} with the fixed matrix $A$,
error vector $e$, and rate $\theta$.
The input distinguisher is $D$: the distributions $P$ and $Q$
above are precisely the two joint distributions in that lemma.
The lemma converts $D$ into a distinguisher $\widetilde D$ for
$r^T A$ versus $U_n$, using only $A,e,\theta$ and oracle access
to $D$.
Define
\[
  \cD(x;\,A,e):=\widetilde D(x).
\]
The lemma's advantage identity gives
\begin{align*}
  \Adv_{\cD(\cdot;\,A,e)}(r^T A,U_n)
  &=(1-2\theta)^w\Adv_D(P,Q)\\
  &>\frac{\varepsilon(1-2\theta)^w}{2t}\\
  &\geq\frac{\varepsilon(1-2\tau)}{2t}.
\end{align*}
All samples and tests in this construction can be generated from
$A,e$, with the global parameters fixed.
Each evaluation of $D$ makes one call to $\cA$, and
\cref{lem:lpn-parity} uses one call to $D$.
The remaining operations take $O(tmn)$ time.
The decoder performs $(W+1)\ell$ trials, each appending one
candidate and using one solver call and $O(tmn)$ additional
operations, which proves the claimed list-size and complexity
bounds.

\subsubsection{Proof of \cref{cor:lpn-bernoulli-errors}}
\label{sec:lpn-proofs-2}

Take the decoder $\cS$ and distinguisher $\cD$ from
\cref{thm:lpn-reduction}.

Fix $A\in\F_2^{m\times n}$.
Call an error $e$ \emph{bad} if $\wt(e)\leq W$ and, for some
secret $s\in\F_2^n$,
\[
  \Pr[s\notin\cS(As+e;\,A)]>2^{-n},
\]
where this probability is over the decoder's randomness.\footnote{For
fixed $A,e$, the uniform secret mask makes this probability the same
for every secret $s$.}
Let $\mathcal B$ be the set of bad errors.
For every secret $s$, averaging over $e\leftarrow\Ber(\eta)^m$
gives
\[
  \Pr[s\notin\cS(As+e;\,A)]
  \leq2^{-n}+\nu+\Pr[e\in\mathcal B].
\]
Thus, if the first alternative of the corollary fails, then
\[
  \Pr[e\in\mathcal B]>\gamma.
\]
For each error $e$ of weight at most $W$, define
\[
  D_e(x):=\cD(x;\,A,e),
  \qquad
  \Delta_e:=\Adv^+_{D_e}(r^T A,U_n),
  \quad r\leftarrow\Ber(\theta)^m.
\]
By \cref{thm:lpn-reduction}, every $e\in\mathcal B$ satisfies
\[
  |\Delta_e|\geq\alpha,
  \qquad
  \alpha:=\frac{\varepsilon(1-2\theta)^W}{2t}.
\]

We construct $\cD_{\mathrm{Ber}}(x;\,A)$ by sampling candidate
errors and estimating the advantages of their associated tests.
All preprocessing is independent of the challenge $x$.
Sample
\[
  N:=\left\lceil\frac{\ln(8/\gamma)}{\gamma}\right\rceil
\]
independent errors from $\Ber(\eta)^m$, discarding those of
weight exceeding $W$.
The probability that none belongs to $\mathcal B$ is at most
\begin{equation}
  (1-\gamma)^N\leq\exp(-\gamma N)\leq\gamma/8.
  \label{eq:bernoulli-error-search-failure}
\end{equation}

For each remaining candidate $e$, take
\[
  K:=\left\lceil\frac{32}{\gamma^2}
       \ln\frac{16N}{\gamma}\right\rceil
\]
independent sample pairs
$r_j\leftarrow\Ber(\theta)^m$ and $u_j\leftarrow U_n$,
for $j\in[K]$, and estimate
\[
  \widehat\Delta_e:=\frac1K\sum_{j=1}^K
    \bigl(D_e(r_j^T A)-D_e(u_j)\bigr).
\]
All evaluations of $D_e$ use fresh independent randomness.
Each summand lies in $[-1,1]$ and has mean $\Delta_e$.
Hoeffding's inequality therefore gives
\begin{align*}
  \Pr\bigl[|\widehat\Delta_e-\Delta_e|>\gamma/4\bigr]
  &\leq2\exp\!\left(-\frac{2K(\gamma/4)^2}{2^2}\right)\\
  &=2\exp(-K\gamma^2/32).
\end{align*}
Conditioning on the sampled candidates and taking a union bound
over their at most $N$ estimates, we obtain
\begin{equation}
  \Pr\bigl[\exists e:\ |\widehat\Delta_e-\Delta_e|>\gamma/4\bigr]
  \leq2N\exp(-K\gamma^2/32)
  \leq\gamma/8,
  \label{eq:bernoulli-advantage-estimation-failure}
\end{equation}
where $e$ ranges over the retained candidates.

Choose a candidate $e^\star$ maximizing $|\widehat\Delta_e|$.
The selected test is
\[
  D^\star(x):=
  \begin{cases}
    D_{e^\star}(x), & \widehat\Delta_{e^\star}\geq0,\\
    1-D_{e^\star}(x), & \widehat\Delta_{e^\star}<0.
  \end{cases}
\]
Output $D^\star(x)$, using fresh randomness for this final
evaluation. If no candidate remains, output $0$.

Let $E$ be the event that a bad error was sampled and all
estimates have error at most $\gamma/4$.
A union bound gives $\Pr[\overline{E}]\leq\gamma/4$
(see \cref{eq:bernoulli-error-search-failure,eq:bernoulli-advantage-estimation-failure}).
When $E$ occurs, some candidate has estimated absolute advantage
at least $\alpha-\gamma/4$, so the selected candidate does as well.
By the output rule, the selected test's acceptance probability on
syndromes minus that on uniform inputs is at least
\[
  |\widehat\Delta_{e^\star}|-\gamma/4\geq\alpha-\gamma/2.
\]
Averaging over the selected test, conditioned on $E$, therefore
gives distinguishing advantage at least $\alpha-\gamma/2$.
Since preprocessing is independent of the challenge, conditioning
on $E$ changes each of the two acceptance probabilities by at
most $\Pr[\overline{E}]$.
The triangle inequality therefore gives
\[
  \Adv_{\cD_{\mathrm{Ber}}(\cdot;\,A)}(r^T A,U_n)
  \geq\alpha-\gamma/2-2\Pr[\overline{E}]
  \geq\alpha-\gamma.
\]

There are $N=O(\gamma^{-1}\log(2/\gamma))$ candidates, and each
estimate uses $2K=O(\gamma^{-2}\log(N/\gamma))$ evaluations of
its test.
By \cref{thm:lpn-reduction}, each evaluation uses one call to
$\cA$ and $O(tmn)$ additional operations.
The preprocessing and final test thus make at most
$2NK+1=O(\gamma^{-3}\log^2(2/\gamma))$ calls to $\cA$ and use
$O(tmn\,\gamma^{-3}\log^2(2/\gamma))$ additional operations.
The decoder's complexity bounds remain the same as in
\cref{thm:lpn-reduction}.

\section{Acknowledgments}
This work was supported by the National Research Foundation, Singapore, under its NRF Fellowship programme, award no. NRF-NRFF14-2022-0010.

The main mathematical ideas in this paper were formulated and
developed by the human authors. AI tools (Anthropic's Claude and
OpenAI's ChatGPT) were used extensively in the writing process.

\bibliographystyle{alpha}
\bibliography{abbrev3,crypto,more-bib}

\appendix
\section{Statistical Bernoulli Perturbations}
\label{app:statistical-bernoulli}

For reference, we give the elementary statistical counterpart of
\cref{thm:bernoulli-removal}. The bitwise-XOR version is
given by Yu and Zhang~\cite[Lemma~3.3]{C:YuZha21}.

\begin{lemma}[Statistical Bernoulli Removal]
\label{lem:statistical-bernoulli}
Let $G$ be a finite group, let $X$ be a $G$-valued random variable,
and fix $g\in G$. Let $0\leq\beta<1/2$, sample
$B\leftarrow\Ber(\beta)$ independently of $X$, and set $Y:=Xg^B$.
Then
\[
  \SD(Y,U_G)\geq(1-2\beta)\SD(X,U_G).
\]
\end{lemma}

\begin{proof}
Set $X_g:=Xg$.
The reverse triangle inequality gives
\begin{align*}
  \SD(Y,U_G)
  &=\SD\bigl((1-\beta)X+\beta X_g,U_G\bigr)\\
  &\geq(1-\beta)\SD(X,U_G)-\beta\SD(X_g,U_G)\\
  &=(1-2\beta)\SD(X,U_G).
\end{align*}
The last equality holds because right translation by $g$ preserves
statistical distance and the uniform distribution.
\end{proof}

Iterating the lemma gives the factor $(1-2\beta)^k$ for $k$
independent Bernoulli perturbations.

\end{document}